\pdfoutput=1
\documentclass[conference]{IEEEtran}

\usepackage{amsmath, amssymb, amsfonts}
\usepackage{bm,xcolor}
\usepackage{graphicx}
\usepackage{booktabs}
\usepackage{algorithm}
\usepackage[noend]{algpseudocode}
\usepackage{microtype}
\usepackage{tikz}
\usepackage{hyperref}

\algrenewcommand{\algorithmiccomment}[1]{\hfill\makebox[2.35cm][l]{\footnotesize$\triangleright$ #1}}

\newtheorem{observation}{Observation}
\newtheorem{model}{Model}

\newcommand{\vect}[1]{\bm{#1}}
\newcommand{\T}{\vect{T}}

\title{Compressive Hyperspectral Imaging with Plasmonic Filters and Subspace Approximate Message Passing}

\author{
\IEEEauthorblockN{Kausthubh Chandramouli}
\IEEEauthorblockA{\textit{North Carolina State University} \\
Raleigh, NC, USA \\
kprabha@ncsu.edu}
\and
\IEEEauthorblockN{Edward Sachet}
\IEEEauthorblockA{\textit{Third Floor Materials} \\
Durham, NC, USA \\
esachet@thirdfloormaterials.com}
\and
\IEEEauthorblockN{Christopher Shelton}
\IEEEauthorblockA{\textit{Third Floor Materials} \\
Durham, NC, USA \\
ctshelto@thirdfloormaterials.com}
\and[\hfill\mbox{}\par\mbox{}\hfill]
\IEEEauthorblockN{Bojko N. Bakalov}
\IEEEauthorblockA{\textit{North Carolina State University} \\
Raleigh, NC, USA \\
bnbakalo@ncsu.edu}
\and
\IEEEauthorblockN{Dror Baron}
\IEEEauthorblockA{\textit{North Carolina State University} \\
Raleigh, NC, USA \\
dzbaron@ncsu.edu}
}

\begin{document}

\maketitle
\thispagestyle{empty}

\begin{abstract}
Snapshot hyperspectral imaging (HSI) systems conventionally tile the focal plane array with narrow-band filters, which reject most incident photons. We present a compressive snapshot HSI sensor design that instead places a broadband plasmonic filter on every pixel. The 25 filters we use transmit 43\% of the incident light on average, about 13 times more than an ideal 10\,nm narrow-band filter. Each pixel then records a single number for a 31-band spectrum, through a structured physical sensing matrix (a defocus blur followed by per-pixel spectral integration) that is far from the random matrices assumed in compressive sensing theory. We start from approximate message passing with an adaptive Wiener denoiser (AMP-3D-Wiener) and adapt it to this matrix. We restrict the spectra to a low-order discrete cosine transform subspace that the filters measure well, make the Wiener denoiser local, and add a measurement-consistent total variation refinement. In simulations on 42 test scenes from five datasets at 30\,dB SNR, the adapted method improves upon AMP-3D-Wiener on every image, by 4.9\,dB on average. Without any training data, it comes within 3.1\,dB of a trained U-Net on the network's own validation scenes, and beats it on two of them.
\end{abstract}

\section{Introduction}

Hyperspectral imaging (HSI) captures a scene as a three-dimensional data cube: a full spatial image at each of tens to hundreds of spectral bands. Conventional snapshot HSI instruments tile the focal plane array (FPA) with narrow-band spectral filters~\cite{monno2015practical}, so that each pixel records one wavelength channel. This design is compact, but each filter rejects most of the incident photons, which restricts practical use to high signal-to-noise ratio (SNR) situations such as brightly lit scenes or long integration times.

We study an alternative in which each FPA pixel carries a broadband plasmonic filter with a spectrally rich, deeply modulated transmission curve. The sensor collects far more photons, but each pixel now records a weighted sum over the whole spectrum rather than one band. With one number per pixel and 31 bands, the measurement rate (measurements per unknown) is only $1/31$, so the spectrum must be decoded computationally. Approximate message passing (AMP)~\cite{donoho2009message} is a natural tool for this compressive sensing problem, and Tan \textit{et al.}~\cite{tan2015compressive} extended it to hyperspectral data with an adaptive Wiener denoiser in a joint wavelet--discrete cosine transform (DCT) domain (AMP-3D-Wiener). One way to apply AMP-3D-Wiener to the plasmonic sensor is to group $3\times3$ pixels into metapixels that share one spectrum to increase the measurement rate, at the cost of spatial resolution.

However, AMP's guarantees assume an independent and identically distributed (i.i.d.) random sensing matrix. Our operator is fixed by physics: a defocus blur followed by a periodic mosaic of a few filters, about as far from i.i.d.\ as a linear operator gets. Run at full resolution on it, AMP-3D-Wiener leaves visible mosaic artifacts and loses much of the spectral shape.

In this paper, we adapt AMP-3D-Wiener to the plasmonic sensor so that it works at full resolution, without metapixels. We describe a 25-filter set that transmits 43\% of light on average (Sec.~\ref{sec:filters}). With 25 filters, the part of each spectrum that no filter sees holds only 0.06\% of the energy, so the main difficulty is spatial rather than spectral (Sec.~\ref{sec:model}). We then restrict each spectrum to a 5-dimensional DCT subspace that the filters measure well, run damped AMP with a local Wiener denoiser in that subspace, and refine the result with total variation (TV) (Sec.~\ref{sec:recon}). On 42 test scenes from five datasets, this improves on AMP-3D-Wiener by 4.9\,dB on average, and on every image (Sec.~\ref{sec:results}). With no training data, it comes within 3.1\,dB of a trained U-Net on the network's 17 validation scenes, beats it on 2 and is within 1.3\,dB on 6 more. Sec.~\ref{sec:conclusion} discusses limitations and future work.

\section{Plasmonic Filter Design and Selection}
\label{sec:filters}

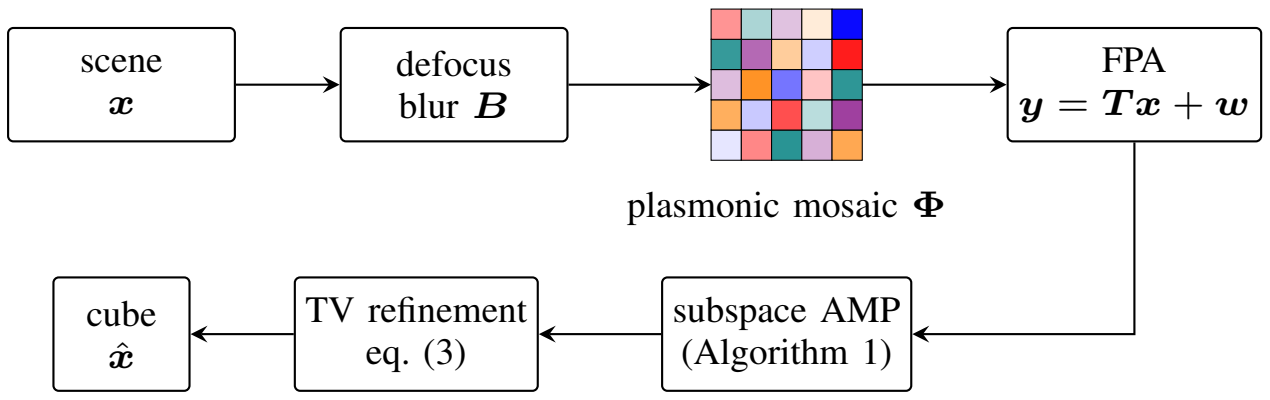
\begin{figure}[t]
\centering
\begin{tikzpicture}[font=\scriptsize, >=stealth,
  box/.style={draw, rounded corners=1pt, align=center, minimum height=0.75cm, minimum width=1.5cm, inner sep=2pt}]
  \node[box] (x) at (0,0) {scene\\$\vect{x}$};
  \node[box] (b) at (2.2,0) {defocus\\blur $\vect{B}$};
  \begin{scope}[shift={(3.9,-0.5)}]
    \foreach \i in {0,...,4} \foreach \j in {0,...,4} {
      \pgfmathtruncatemacro{\c}{mod(37*\i+53*\j+11*\i*\j,90)+10}
      \pgfmathtruncatemacro{\m}{mod(3*\i+2*\j,5)}
      \ifcase\m \def\hue{blue}\or \def\hue{teal}\or \def\hue{orange}\or \def\hue{red}\or \def\hue{violet}\fi
      \draw[fill=\hue!\c!white, very thin] (0.2*\i,0.2*\j) rectangle ++(0.2,0.2);}
  \end{scope}
  \node[align=center] at (4.4,-0.82) {plasmonic mosaic $\vect{\Phi}$};
  \node[box] (y) at (6.7,0) {FPA\\$\vect{y} = \T\vect{x}+\vect{w}$};
  \draw[->] (x) -- (b); \draw[->] (b) -- (3.9,0); \draw[->] (4.9,0) -- (y);
  \node[box] (a) at (4.4,-1.65) {subspace AMP\\(Algorithm~\ref{alg:samp})};
  \node[box] (t) at (1.95,-1.65) {TV refinement\\eq.~\eqref{eq:tv}};
  \node[box, minimum width=0.9cm] (h) at (0,-1.65) {cube\\$\hat{\vect{x}}$};
  \draw[->] (y.south) |- (a.east); \draw[->] (a) -- (t); \draw[->] (t) -- (h);
\end{tikzpicture}
\caption{Block diagram: sensor (top) and reconstruction (bottom).}
\label{fig:system}
\end{figure}

The filters consist of aluminum nano-antenna arrays patterned on a silicon nitride (SiN)-coated quartz substrate. The SiN layer acts as a $\lambda/4$-type high-index cavity that enhances the plasmonic resonance, and aluminum has a Drude-like response across the entire visible band. Varying the unit-cell dimensions and antenna shapes produces a large library of transmission functions from a single manufacturable process.

We precompute more than 10{,}000 designs with finite-difference time-domain (FDTD) simulation, using dielectric functions measured by ellipsometry on fabricated films. Filter selection is then an integer optimization: choose $n$ filters (typically $n = 9$--$25$) that make reconstruction easier. We solve it with self-adaptive differential evolution (SADE)~\cite{qin2005self}, minimizing the mutual coherence of the filter matrix plus two penalties. The first, $\texttt{min\_T}$, enforces a minimum collective transmission at every wavelength; the second, $\texttt{min\_amp}$, requires each filter to swing by a prescribed modulation depth across the band.

In this paper, we use a set of $n = 25$ filters arranged in a $5\times5$ tile that repeats across the FPA. Fig.~\ref{fig:system} shows where the filters sit in the system. The set transmits 43\% of the incident light on average (25--56\% per filter), and every filter swings by at least 45\% in transmission across 400--700\,nm. For comparison, an ideal 10\,nm narrow-band filter passes $1/31 \approx 3\%$ of a flat 400--700\,nm spectrum, so the broadband mosaic collects about 13 times more light.

To verify the library, we fabricated 16-element filter sets by e-beam lithography and aluminum lift-off; measured and simulated transmission agree well across 400--700\,nm. The 25-filter set is drawn from this validated library, but has not itself been fabricated yet.

\section{Physical Sensing Model}
\label{sec:model}

\subsection{Forward model}

Let $\vect{x} \in \mathbb{R}^{H\times W\times L}$ be the reflectance cube of a scene, with $L = 31$ bands from 400 to 700\,nm in 10\,nm steps. Each pixel $p$ carries one filter with transmission $\vect{f}_p \in \mathbb{R}^{L}$, taken from the $5\times5$ tile. The FPA records one number per pixel:
\begin{equation}
  y_p = \vect{f}_p^{\top} (\vect{B}\vect{x})_p + w_p,
  \quad\text{that is,}\quad
  \vect{y} = \T\vect{x} + \vect{w},\ \ \T = \vect{\Phi}\vect{B}.
  \label{eq:forward}
\end{equation}
Here, $\vect{B}$ is a Gaussian defocus blur with standard deviation $\sigma$ pixels, applied to each band, and $\vect{\Phi}$ performs the per-pixel spectral integration. The noise $\vect{w}$ is white Gaussian with standard deviation $\sigma_w$. We set $\sigma_w$ from the measurement SNR, $\sigma_w = \overline{|\T\vect{x}|}\cdot 10^{-\mathrm{SNR}/20}$, where the bar denotes the mean.

\subsection{What the mosaic measures}

Let $\vect{\Phi}_0 \in \mathbb{R}^{25\times31}$ be the matrix whose rows are the 25 distinct filters. The measurement of a pixel constrains only one direction of its spectrum. We divide the spectrum of pixel $p$ into three orthogonal parts:
\begin{itemize}
  \item $S_1 = \mathrm{span}(\vect{f}_p)$, measured by the pixel's own filter;
  \item $S_2 = \mathrm{row}(\vect{\Phi}_0) \ominus S_1$, measured only by the neighboring filters in the tile;
  \item $S_3 = \mathrm{null}(\vect{\Phi}_0)$, measured by no filter at all.
\end{itemize}
$S_3$ has dimension $31 - 25 = 6$. $S_2$ is where spatial structure helps: a smooth scene looks almost the same at neighboring pixels, so their filters stand in for those this pixel lacks.

\begin{observation}
\label{obs:baseband}
If each band of $\vect{x}$ is spatially band-limited to the base cell of the $5\times5$ tile (spatial frequencies below $1/10$ cycles/pixel in each direction), then the 25 shifted copies (aliases) of the spatial spectrum produced by the mosaic determine $\vect{\Phi}_0\vect{x}_p$ at every pixel. Only the $S_3$ component remains unknown.
\end{observation}

The argument is the one behind demosaicking in color cameras. Natural scenes come close to the condition. On 17 natural test cubes, 93.6\% of the spatial power of the $\mathrm{row}(\vect{\Phi}_0)$ coefficients lies inside the base cell, while $S_3$ holds only 0.06\% of the total energy. Hence, the hard part of the problem is spatial ($S_2$), not spectral ($S_3$).

Observation~\ref{obs:baseband} also explains the role of the blur: a pixel can borrow its neighbors' filters only if the scene changes little between them, and $\vect{B}$ encourages this, like the optical low-pass filter of a Bayer camera. Our experiments agree: every method performs worse without blur ($\sigma = 0$) than with it (Sec.~\ref{sec:results}).

\section{Reconstruction}
\label{sec:recon}

\subsection{Starting point: AMP-3D-Wiener}

AMP-3D-Wiener reconstructs $\vect{x}$ with AMP~\cite{donoho2009message, tan2015compressive}:
\begin{equation}
\begin{aligned}
  \vect{x}^{t+1} &= \eta_t\!\left(\T^{\top}\vect{r}^t + \vect{x}^t\right), \\
  \vect{r}^t &= \vect{y} - \T\vect{x}^t + \tfrac{1}{R}\,\vect{r}^{t-1}\left\langle \eta'_{t-1}\!\left(\T^{\top}\vect{r}^{t-1}+\vect{x}^{t-1}\right)\right\rangle,
\end{aligned}
\label{eq:amp}
\end{equation}
where $R$ is the measurement rate, $\langle\cdot\rangle$ averages over entries, and the last term is the Onsager correction, which for an i.i.d.\ matrix makes the noise entering the denoiser $\eta_t$ approximately white and Gaussian. The denoiser is a Wiener filter in the domain $\vect{\Psi} = \mathrm{DCT}_{1\mathrm{D}} \otimes \mathrm{DWT}_{2\mathrm{D}}$ (a 2D wavelet transform over space, a 1D DCT over wavelength). It shrinks each subband by $v/(v+\tau_t)$, where $v$ is the subband's signal variance and $\tau_t$ the noise variance.

On the operator~\eqref{eq:forward}, AMP-3D-Wiener~\eqref{eq:amp} breaks down in three ways. First, $\T$ is far from i.i.d., so the Onsager term over-corrects. Second, one variance per subband ignores that the mosaic error is periodic, leaving a grid artifact at the tile period. Third, AMP estimates all 31 bands at every pixel, but the filters measure the high-order spectral directions poorly, so those estimates are mostly noise. Secs.~\ref{sec:subspace} and~\ref{sec:algorithm} address the last two issues.

For the first, we drop the Onsager term, since the textbook term over-corrects here and a correctly scaled one has no measurable effect. Instead, we use damping and rather than replacing an iterate $\vect{u}^t$ with its new value $\vect{u}_{\mathrm{new}}$, we move a fraction $d \in (0,1]$ of the way: $\vect{u}^{t+1} = d\,\vect{u}_{\mathrm{new}} + (1-d)\,\vect{u}^t$. Damping slows AMP down but often helps it converge, especially for non-i.i.d.\ matrices~\cite{rangan2019convergence}. Our AMP-3D-Wiener baseline is damped too: it runs at full resolution with $d = 0.1$ in place of the Onsager term, one variance per subband, and 500 iterations, tuned like ours (Sec.~\ref{sec:setup}).

\subsection{Spectral subspace}
\label{sec:subspace}

Natural reflectance spectra are smooth, so most of their energy lies in a few low-order DCT components.

\begin{model}
\label{mod:subspace}
Each spectrum lies in the span of the first $k$ orthonormal DCT vectors: $\vect{x}_p = \vect{D}_k\vect{a}_p$, where $\vect{D}_k \in \mathbb{R}^{L\times k}$ and $\vect{a}_p \in \mathbb{R}^k$ are the subspace coefficients of pixel $p$. The sensing operator on the coefficients is $\T_k = \T(\vect{I}\otimes\vect{D}_k)$.
\end{model}

Model~\ref{mod:subspace} reduces the unknowns from 31 to $k$ per pixel. It helps only if the subspace keeps the energy of real spectra and the filters measure it well; Table~\ref{tab:subspace} checks both. The energy column is the fraction of $\|\vect{x}\|^2$ kept by $\vect{D}_k$ on our 42 test scenes. The last column is the smallest singular value of $\vect{\Phi}_0\vect{D}_k$, the gain of the worst-seen direction (we scale $\vect{\Phi}_0$ so that its largest singular value is 7.15). At $k = 5$ the subspace keeps 99.3\% of the energy on average, and every direction is seen with gain at least 0.51; by $k = 25$ the gain collapses. In tuning, $k = 6$ and $k = 8$ were 0.3 and 0.8\,dB worse than $k = 5$ after TV.

\begin{table}[t]
\centering
\caption{Subspace energy and filter gain}
\label{tab:subspace}
\footnotesize
\begin{tabular}{@{}ccc@{}}
\toprule
$k$ & DCT energy (mean / worst scene) & $\sigma_{\min}(\vect{\Phi}_0\vect{D}_k)$ \\
\midrule
4  & 0.987 / 0.884 & 0.55 \\
\textbf{5}  & \textbf{0.993 / 0.923} & \textbf{0.51} \\
10 & 0.998 / 0.956 & 0.30 \\
25 & 0.9997 / 0.993 & 0.011 \\
\bottomrule
\end{tabular}
\end{table}

AMP-3D-Wiener is the case $k = 31$: its Wiener filter softly shrinks the high-order spectral DCT coefficients, whereas the subspace removes them outright. The price is spectral resolution. The highest DCT vector at $k = 5$ has two cycles over 300\,nm, so features narrower than about 75\,nm are smoothed away.

\subsection{Subspace damped AMP with a local Wiener denoiser}
\label{sec:algorithm}

Algorithm~\ref{alg:samp} runs AMP on the subspace coefficients $\vect{a}$, with two changes from~\eqref{eq:amp}: damping in place of the Onsager term, and a local Wiener denoiser.

\begin{algorithm}[t]
\caption{Subspace damped AMP, local Wiener denoiser}
\label{alg:samp}
\begin{algorithmic}[1]
\Require $\vect{y}$, $\T_k$, transform $\vect{\Psi}$ (2D wavelet per channel), damping $d$, window $w$
\State $\vect{a}^0 \gets \vect{0}$, $\vect{r}^{-1} \gets \vect{y}$
\For{$t = 0, 1, \dots, t_{\max}-1$}
  \State $\vect{r}^t \gets d\,(\vect{y} - \T_k\vect{a}^t) + (1-d)\,\vect{r}^{t-1}$ \Comment{damped residual}
  \State $\vect{q}^t \gets \vect{a}^t + \T_k^{\top}\vect{r}^t$ \Comment{pseudo-data}
  \State $\tau_t \gets \|\vect{r}^t\|^2/m$ \Comment{noise variance}
  \State $\vect{\theta} \gets \vect{\Psi}\vect{q}^t$; shrink each $\theta_i$ by $v_i/(v_i+\tau_t)$
  \Statex \hspace{\algorithmicindent} with $v_i = \max\!\big(0,\, \overline{\theta^2}_{w\times w}(i) - \tau_t\big)$
  \State $\vect{a}^{t+1} \gets d\,\vect{\Psi}^{\top}\vect{\theta} + (1-d)\,\vect{a}^t$ \Comment{damped update}
\EndFor
\State \Return $\hat{\vect{x}}_p = \vect{D}_k\vect{a}_p$ at every pixel $p$
\end{algorithmic}
\end{algorithm}

Here, $m = HW$, and $\overline{\theta^2}_{w\times w}(i)$ is the mean of $\theta^2$ over a $w\times w$ window around coefficient $i$ in its subband. In words, each iteration takes a damped step towards the measurements, then keeps the coefficients whose neighborhood carries more energy than the noise, and shrinks the rest towards zero.

The local window is the device Tan \textit{et al.}\ used in the original 2D AMP-Wiener~\cite{tan2015amp}. Here, because the variance is estimated locally, the denoiser is less likely to treat the periodic mosaic error as a signal, which suppresses the grid artifact. We use a 3-level sym4 wavelet, $w = 3$, $k = 5$, $d = 0.55$ and $t_{\max} = 500$.

\subsection{Measurement-consistent TV refinement}
\label{sec:tv}

AMP's output still carries some noise in flat regions and blur at edges, so we refine it with TV~\cite{rudin1992tv}:
\begin{equation}
  \hat{\vect{x}} = \arg\min_{\vect{x}\geq 0}\ \tfrac{1}{2}\|\T\vect{x}-\vect{y}\|_2^2 + \lambda\,\mathrm{TV}(\vect{x}),
  \label{eq:tv}
\end{equation}
where $\mathrm{TV}$ is the vectorial (joint over bands) total variation, which favors piecewise-constant images with edges shared across bands. We solve~\eqref{eq:tv} with the Condat--V\~u primal--dual method~\cite{condat2013primal, vu2013splitting} for 200 iterations, starting from the AMP output; the data term keeps the refinement consistent with $\vect{y}$. The weight needs no per-noise tuning: in a sweep at 20, 30 and 40\,dB SNR the best $\lambda$ tracked the noise standard deviation, so we set $\lambda = 0.75\,\sigma_w$.

\section{Experiments}
\label{sec:results}

\begin{figure*}[t]
  \centering
  \includegraphics[width=0.72\textwidth]{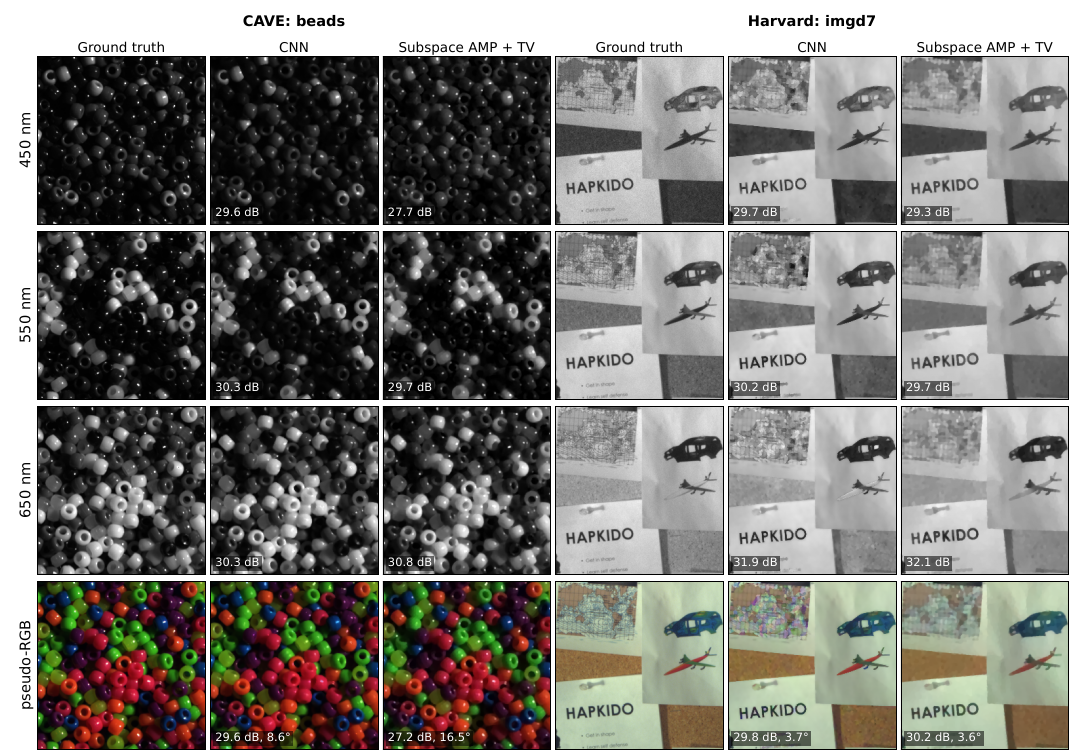}
  \caption{Reconstructions of two CNN validation scenes at 450, 550 and 650\,nm, and in pseudo-RGB (5$\times$5 mosaic, $\sigma = 1$, 30\,dB). Each panel shows the central 256$\times$256 region; the numbers are band PSNR, or PSNR and SAM for the RGB row, computed on the full 512$\times$512 image.}
  \label{fig:bands}
\end{figure*}

\subsection{Setup}
\label{sec:setup}

\textit{Data.} We test on 512$\times$512 center crops. These are the 17 held-out validation cubes of the CNN baseline, which include CAVE~\cite{yasuma2010cave} and Harvard~\cite{chakrabarti2011harvard} scenes; the five Tokyo charts~\cite{monno2015practical}; and five scenes each from HS-SOD~\cite{imamoglu2018hssod}, CAVE, Harvard, and PRISMA~\cite{cogliati2021prisma}. All cubes have 31 bands over 400--700\,nm, scaled to $[0,1]$. Unless stated otherwise, we use $\sigma = 1$ pixel and 30\,dB measurement SNR.

\textit{Tuning.} We tuned $k$, $d$, $t_{\max}$, $w$ and the factor in $\lambda$ on 11 images: the five Tokyo charts and six HS-SOD scenes. We tuned $d$ and iterations of AMP-3D-Wiener on the same images. The HS-SOD tuning scenes appear in no test set, but the Tokyo charts do, so the Tokyo column of Table~\ref{tab:scenes} is not an independent test. One Harvard image also appears in both test groups, as different crops.

\textit{Metrics.} We report PSNR, SSIM~\cite{wang2004ssim} and the spectral angle mapper (SAM)~\cite{kruse1993sam}, the mean angle between the true and reconstructed spectra, which measures spectral shape independently of brightness.

\textit{CNN baseline.} The CNN is a U-Net~\cite{ronneberger2015unet} with about 5.8 million parameters and a physical data-consistency layer, trained on open-source HSI data for the same 25-filter mosaic. We have its stored outputs only on its 17 validation cubes.

\textit{Runtime.} On one CPU thread (Apple M3), subspace AMP takes about 3 minutes per 512$\times$512$\times$31 cube, and about 5 minutes with TV.

\subsection{Comparison with a trained CNN}

Table~\ref{tab:cnn} compares the methods (mean, with standard deviation for PSNR). The CNN's training noise and blur are not fully documented, so we report our method both with blur ($\sigma = 1$) and without it ($\sigma = 0$).

\begin{table}[t]
\centering
\caption{CNN validation scenes (17 images, 30\,dB)}
\label{tab:cnn}
\footnotesize
\begin{tabular}{@{}lccc@{}}
\toprule
Method & PSNR (dB) & SSIM & SAM ($^\circ$) \\
\midrule
AMP-3D-Wiener, $\sigma = 1$ & 24.94 $\pm$ 3.51 & 0.74 & 13.5 \\
Subspace AMP, $\sigma = 1$ & 27.07 $\pm$ 3.36 & 0.78 & 10.9 \\
Subspace AMP + TV, $\sigma = 0$ & 24.27 $\pm$ 4.69 & 0.84 & 12.4 \\
Subspace AMP + TV, $\sigma = 1$ & 29.82 $\pm$ 3.58 & 0.89 & 7.2 \\
CNN (trained) & \textbf{32.91 $\pm$ 3.57} & \textbf{0.94} & \textbf{4.2} \\
\bottomrule
\end{tabular}
\end{table}

The trained CNN is 3.1\,dB ahead of ours on average, but the gap varies widely. Ours wins on 2 of the 17 scenes (by 3.2 and 0.4\,dB) and is within 1.3\,dB on 6 more, while the largest gaps, about 9\,dB, occur on four similar scenes. Against AMP-3D-Wiener, ours gains 4.9\,dB and wins on all 17.

\subsection{Comparison with AMP-3D-Wiener across datasets}

\begin{table}[t]
\centering
\caption{PSNR (dB) on 25 scenes, five per dataset (30\,dB, $\sigma = 1$)}
\label{tab:scenes}
\footnotesize
\setlength{\tabcolsep}{4pt}
\begin{tabular}{@{}lcccccc@{}}
\toprule
Method & CAVE & Harv. & HS-SOD & PRISMA & Tokyo & Mean \\
\midrule
AMP-3D-Wiener & 28.0 & 30.5 & 25.9 & 26.0 & 24.7 & 27.00 \\
Subspace AMP & 29.6 & 31.5 & 29.9 & 27.2 & 27.8 & 29.20 \\
+ TV & \textbf{32.4} & \textbf{34.0} & \textbf{31.7} & \textbf{29.1} & \textbf{32.0} & \textbf{31.85} \\
\bottomrule
\end{tabular}
\end{table}

Table~\ref{tab:scenes} extends the AMP comparison to 25 further scenes. The CNN is not included, since we do not have its outputs there. Among the three, our method with TV is best on every dataset and beats AMP-3D-Wiener on all 25 scenes in PSNR, SSIM and SAM; on average PSNR rises by 4.9\,dB and SAM falls from 11.9$^\circ$ to 6.1$^\circ$. The gain is largest on the Tokyo charts (7.3\,dB), whose edges and flat patches suit TV, although they were also tuning images. It is smallest on PRISMA (about 3\,dB).

\subsection{Ablation study}

Table~\ref{tab:ablation} removes the parts of our method one at a time. The last row is AMP-3D-Wiener with its own damping; the other rows use ours.

\begin{table}[t]
\centering
\caption{Ablation, 20 scenes at 256$^2$ (30\,dB, $\sigma = 1$). PSNR (dB) / SAM ($^\circ$).}
\label{tab:ablation}
\footnotesize
\begin{tabular}{@{}llcc@{}}
\toprule
$k$ & Wiener & AMP only & + TV \\
\midrule
5  & local  & \textbf{28.23} / 8.6 & \textbf{30.71} / \textbf{5.9} \\
5  & global & 27.32 / 9.1 & 30.67 / 6.0 \\
31 & local  & 22.86 / 17.0 & 28.72 / 7.8 \\
31 & global & 22.11 / 17.6 & 28.11 / 8.2 \\
\midrule
\multicolumn{2}{@{}l}{AMP-3D-Wiener} & 26.27 / 10.8 & --- \\
\bottomrule
\end{tabular}
\end{table}

The subspace is the largest gain apart from TV: removing it costs 2.0\,dB after TV and over 5\,dB before. The local Wiener denoiser helps before TV (0.9\,dB), but after TV the two denoisers are equivalent, likely because TV also removes the grid artifact. AMP-3D-Wiener beats both $k = 31$ rows without TV, likely because our damping was tuned for $k = 5$, so those rows may overstate the cost of removing the subspace. TV accounts for much of the gain: it adds 6.0\,dB to the $k = 31$ global row and 2.5\,dB to ours.

\subsection{Images and spectra}

Fig.~\ref{fig:bands} shows two of the CNN's validation scenes, chosen as one where the CNN wins and one of the two where our method does. On the CAVE beads, the CNN is 2.4\,dB ahead: our band images are close to its at 550 and 650\,nm, but softer at 450\,nm and less saturated in color (SAM 16.5$^\circ$ against 8.6$^\circ$). On the Harvard scene ours is 0.4\,dB ahead; the CNN paints false color into the fine texture of the map at top left, while ours stays close to the ground truth.

\begin{figure}[t]
  \centering
  \includegraphics[width=\columnwidth]{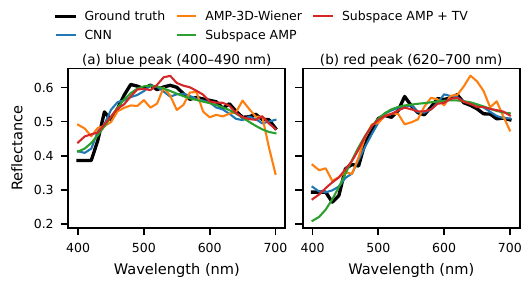}
  \caption{Spectra at two pixels of the Harvard scene in Fig.~\ref{fig:bands}. Among bright, unsaturated, smooth pixels with a blue (a) or red (b) peak, we show the one at the median error of our method.}
  \label{fig:spectra}
\end{figure}

In Fig.~\ref{fig:spectra}, our method and the CNN both follow the true spectrum more closely than AMP-3D-Wiener, which oscillates around it. Over all pixels of this scene, our spectral RMSE is below the CNN's at 41\% of pixels, and the median per-pixel spectral angle (the SAM of Sec.~\ref{sec:setup}, before averaging) is 2.5$^\circ$ for both. The beads are harder for us: our RMSE is the lower one at only 11\% of pixels.

\subsection{Spatial resolution}

The operator itself limits the finest detail that any method can recover. We project the ground truth onto the row space of $\T$ (the only part of $\vect{x}$ that reaches $\vect{y}$) and find where the effective transfer function of that projection falls below 0.5. At $\sigma = 1$ this cut-off is about 0.33 cycles/pixel, and by 0.4 cycles/pixel the operator passes only about 10\% of the signal. Our reconstructions reach 0.24--0.27 cycles/pixel, against 0.21--0.22 for AMP-3D-Wiener and 0.34 for the CNN, whose learned prior fills in detail the measurements barely constrain.

\section{Conclusion}
\label{sec:conclusion}

We presented a broadband plasmonic HSI sensor design that collects about 13 times more light than a narrow-band mosaic, and adapted AMP-3D-Wiener to its physics with a spectral subspace, damping, a local Wiener denoiser and TV refinement. The adapted method works at full resolution, improves on AMP-3D-Wiener on every test scene, by 4.9\,dB on average, and comes within 3.1\,dB of a trained CNN without training data.

Several limitations remain. The CNN's training noise and blur are not fully documented, so Table~\ref{tab:cnn} may not give identical measurements for both methods. We evaluated at one noise level and one noise draw. The 25-filter set has not yet been fabricated. The TV step refines all 31 bands rather than the subspace, and occasionally adds small band-to-band ripple.

The most direct extension is a better data step: a linear minimum mean squared error step, as in vector AMP~\cite{rangan2019vamp}, gave about 1\,dB in early tests. Unrolling Algorithm~\ref{alg:samp} into a network trained with the physical $\T$~\cite{metzler2017learned} would combine the two approaches compared here. On the hardware side, $\sigma_{\min}(\vect{\Phi}_0\vect{D}_k)$ is a natural objective for filter selection.

\section*{Acknowledgment}
This work was supported by the U.S. Department of the Air Force under Phase~I STTR Contract No.~FA2541-25-P-B030. Claude Opus 5.5 (Anthropic) was used to assist with drafting sections of the manuscript, writing code, and conducting literature reviews. The authors reviewed all such content and assume full responsibility for it.

\bibliographystyle{IEEEtran}
\bibliography{references}

\end{document}